\documentclass[11pt,letterpaper]{article}
\usepackage[margin=1in]{geometry}
\usepackage[T1]{fontenc}
\usepackage{lmodern,amsmath,amssymb,graphicx,booktabs,calc,array,xurl}
\usepackage[font=small,labelfont=bf]{caption}
\usepackage{xcolor}
\definecolor{ink}{RGB}{15,68,119}
\usepackage[colorlinks,allcolors=ink,bookmarksnumbered]{hyperref}
\hypersetup{pdftitle={Complete Local Degeneracy Aggregation for Surface-Code Decoding via Constraint-Preserving Simulated Bifurcation},pdfauthor={Jiapei Zhuang, Yaocheng Chen}}
\begin{document}
\begin{center}
{\LARGE\bfseries Complete Local Degeneracy Aggregation for\\[3pt]
Surface-Code Decoding via\\[3pt]
Constraint-Preserving Simulated Bifurcation\par}
\vspace{1.1em}
{\large Jiapei Zhuang$^{1}$ and Yaocheng Chen$^{2,*}$\par}
\vspace{.6em}
\small
$^1$Quantum Science Center of Guangdong-Hong Kong-Macao Greater Bay Area,\\
Shenzhen 518045, China\\[3pt]
$^2$Instituto de Astronomia, Geof\'isica e Ci\^encias Atmosf\'ericas (IAG-USP),\\
Universidade de S\~ao Paulo, Rua do Mat\~ao 1226, S\~ao Paulo, 05508-090, SP, Brazil\\[5pt]
$^*$Corresponding author: \href{mailto:yaochengchen@usp.br}{yaochengchen@usp.br}
\end{center}
\begin{abstract}
Degeneracy in quantum error correction means the most probable physical error does not generally maximize logical-class probability. We combine constraint-preserving simulated bifurcation (CP-SB) with complete stabilizer-orbit expansion (SOE) to bridge low-energy search and maximum-likelihood decoding. Bifurcation dynamics in independent stabilizer-generator coordinates enforce feasibility without penalty terms. Around each class's lowest-energy candidate, SOE sums exact Boltzmann weights over a complete generator-space Hamming ball, incorporating unvisited degenerate errors. At radius two, overlap-corrected histogram counting evaluates this local mass in linear time under bounded locality. On rotated surface codes under code-capacity depolarizing noise, fixed-budget CP-SB with radius-two SOE outperforms matching and correlated belief propagation with ordered-statistics post-processing in all 54 held-out conditions and stays within 1.1513 times the exact or matrix-product-state reference up to distance 9. At distance 13, histogram counting accelerates radius-two aggregation (14,197 class configurations) roughly 4,300-fold to 0.816 ms, improving over candidate-only inference while clarifying work--depth tradeoffs against simulated annealing.
\end{abstract}
\section{Introduction}\label{sec:intro}

Quantum error correction (QEC) underpins fault-tolerant quantum computation by protecting logical states against physical noise through redundant encoding and syndrome-based recovery \cite{ref1}. Recent hardware milestones have demonstrated surface-code memories operating below threshold and key elements of integrated fault-tolerant architectures \cite{ref2,ref3}. Crucially, the classical decoder that maps measured syndromes to logical corrections directly limits memory performance, as highlighted by accuracy gains achieved on experimental surface-code data \cite{ref4}. Scaling QEC therefore requires classical decoding algorithms that combine near-maximum-likelihood accuracy with transparent, controllable computational cost.

A central structural difficulty in QEC decoding is quantum degeneracy: physical errors differing by a stabilizer act identically on encoded information, so maximum-likelihood (ML) decoding must select the logical equivalence class with the largest total probability rather than the single most probable error \cite{ref5}. In an Ising or combinatorial optimization formulation, even a global minimum-energy error can belong to a suboptimal logical class. Existing decoder families address complementary aspects of this gap---minimum-weight perfect matching (MWPM) \cite{ref6} and belief propagation with ordered-statistics post-processing (BP+OSD) \cite{ref7} prioritize fast error finding, whereas tensor-network contraction \cite{ref8,ref9} and stochastic sampling methods such as Markov-chain Monte Carlo, population annealing, and worm algorithms \cite{ref10,ref11,ref12} estimate class partition functions directly. Physics-inspired Ising decoders \cite{ref13,ref14,ref15,ref16,ref17} offer an attractive optimization interface, yet leave two core design questions open: how to search strictly feasible error landscapes without penalty distortion, and how to transform low-energy search outputs into accurate logical-class mass estimates without prohibitive enumeration. In this work, we address both challenges through three coupled components: \emph{constraint-preserving generator-space search} via simulated bifurcation (CP-SB), \emph{complete stabilizer-orbit expansion} (SOE) over prescribed generator-space neighborhoods, and \emph{overlap-corrected histogram counting} for exact linear-time radius-two evaluation.

Physics-inspired Ising formulations already bridge quantum decoding and dynamical optimization. Digital Annealer decoders cast decoding as quadratic unconstrained binary optimization and extend to circuit-level noise \cite{ref13,ref14}, whereas stabilizer-generator coordinates enforce syndrome constraints exactly on surface and color codes \cite{ref15,ref16}, and iterative low-order solvers decompose cross-type correlations \cite{ref17}. Within dynamical Ising solvers, simulated bifurcation (SB) translates the adiabatic evolution of Kerr-nonlinear parametric oscillators \cite{ref18,ref19} into classical symplectic position--momentum updates \cite{ref20}. Because SB updates all variables synchronously, it maps naturally onto parallel GPU \cite{ref20,ref21,ref22} and FPGA \cite{ref23,ref24,ref25} architectures and has been extended to thermal and edge-of-chaos dynamics \cite{ref26,ref27}, higher-order Hamiltonians \cite{ref28}, and discrete-phase or Potts variables \cite{ref29,ref30}. However, stronger search dynamics alone still target individual low-energy states rather than logical-class sums. Recent efforts combine search with class-probability estimation through truncated free energies built from stochastically visited candidates \cite{ref31} or probabilistic partition-function formulations \cite{ref32}. By contrast, as summarized in Table~\ref{tab:comparison}, our complete stabilizer-orbit expansion sums a \emph{complete} prescribed generator-space Hamming ball around a single low-energy center per logical class, deterministically incorporating stabilizer-equivalent errors absent from the search trajectory; at radius two, overlap-corrected histogram counting exploits bounded physical-support locality to evaluate the entire quadratic neighborhood exactly in $O(m)$ local work without explicit pair enumeration.

\begin{table*}[t]
\caption{Conceptual positioning of decoding paradigms on 2D topological stabilizer codes under depolarizing noise.}\label{tab:comparison}
\centering\small
\begin{tabular}{@{}
  >{\raggedright\arraybackslash}p{0.18\linewidth}
  >{\raggedright\arraybackslash}p{0.23\linewidth}
  >{\raggedright\arraybackslash}p{0.24\linewidth}
  >{\raggedright\arraybackslash}p{0.23\linewidth}@{}}
\toprule
Decoder family & Search / inference target & Degeneracy summation set & Unvisited degenerate errors included? \\
\midrule
MWPM \cite{ref6} & Minimum-weight matching on separated error graphs & Single matched error per Pauli component & No \\
Correlated BP+OSD \cite{ref7} & Marginal message passing + linear post-processing & Single feasible solution after OSD & No \\
Tensor network / MPS \cite{ref8,ref9} & Approximate full-class partition function $Z_L$ & Full logical class (via bond-truncated contraction) & Yes (approximate) \\
MCMC / PA / Worm \cite{ref10,ref11,ref12} & Partition-function or ratio estimation & Stochastically sampled chain configurations & Only if visited by sampler \\
Truncated free energy \cite{ref31} & Stochastic search + free-energy aggregation & Unique candidates visited during search & No (visited pool only) \\
\textbf{CP-SB + SOE (this work)} & \textbf{Constraint-preserving search + exact local mass $\widehat Z_L^{(2)}$} & \textbf{Complete generator-space Hamming ball $\mathcal{B}_2(u_L^*)$} & \textbf{Yes (exact via $O(m)$ histogram kernel)} \\
\bottomrule
\end{tabular}
\end{table*}

We benchmark the resulting CP-SB + SOE decoder on rotated planar surface codes ($d = 3$--$13$) under code-capacity depolarizing noise across 54 held-out conditions (7.12 million shots) against MWPM, correlated BP+OSD, a matched constraint-preserving simulated-annealing (CP-SA) control, and an exact or matrix-product-state (MPS) reference (REF). Building on the stabilizer-coordinate representation, our main contributions are threefold:
\begin{itemize}
\item \textbf{Constraint-preserving search paired with complete stabilizer-orbit expansion.} CP-SB explores each logical class natively in stabilizer-generator coordinates without penalty terms or auxiliary spins, using exact discrete flip-energy forces; SOE then aggregates the exact Boltzmann weight over the complete generator-space ball around each class center, explicitly capturing unvisited degenerate errors and outperforming MWPM and correlated BP+OSD across all 54 held-out conditions (staying within $1.1513\times$ REF up to $d=9$).
\item \textbf{Exact $O(m)$ overlap-corrected histogram counting at radius two.} Exploiting disjoint-support additivity via single-flip histogram self-convolution plus local overlap corrections evaluates all $1 + m + \binom{m}{2}$ radius-two configurations (14,197 per class at $d=13$) exactly in linear local time under bounded support and overlap degree. At $d=13$, this kernel accelerates the radius-two aggregation stage by roughly $4{,}300\times$ (from $3.540\text{ s}$ to $0.816\text{ ms}$), increasing median end-to-end time by only $68$--$122~\mu\text{s}$ while substantially improving accuracy over lowest-energy candidate selection (candidate-MAP) at fixed candidate pools.
\item \textbf{Controlled accuracy--resource and search-dynamics separation.} Paired budget studies and matched CP-SA controls decouple search effort from local aggregation, quantifying how increased search steps substantially narrow the larger-distance gap ($d = 11, 13$) and separating total flip-energy evaluations, parallel update rounds, and implementation-specific CPU runtimes.
\end{itemize}

The remainder of this paper is organized as follows. Section~\ref{sec:methods} constructs the CP-SB search, complete stabilizer-orbit expansion, overlap-corrected radius-two histogram kernel, and matched CP-SA control. Section~\ref{sec:eval} defines the evaluation stages, baselines, statistical protocol, resource metrics, and scope boundaries. Section~\ref{sec:results} presents held-out accuracy, finite-size budget scaling, fixed-pool aggregation gains, and computational costs. Sections~\ref{sec:discussion} and~\ref{sec:conclusion} discuss mechanisms, parallel hardware considerations, extensions, and limitations before concluding. Appendix~\ref{app:identities} derives the exact mathematical identities and locality conditions, and the Supplementary Information provides extended resource slices and paired effect-size comparisons.

\section{Decoder construction}\label{sec:methods}

\begin{figure*}[t]
\centering\includegraphics[width=\textwidth,height=0.48\textheight,keepaspectratio]{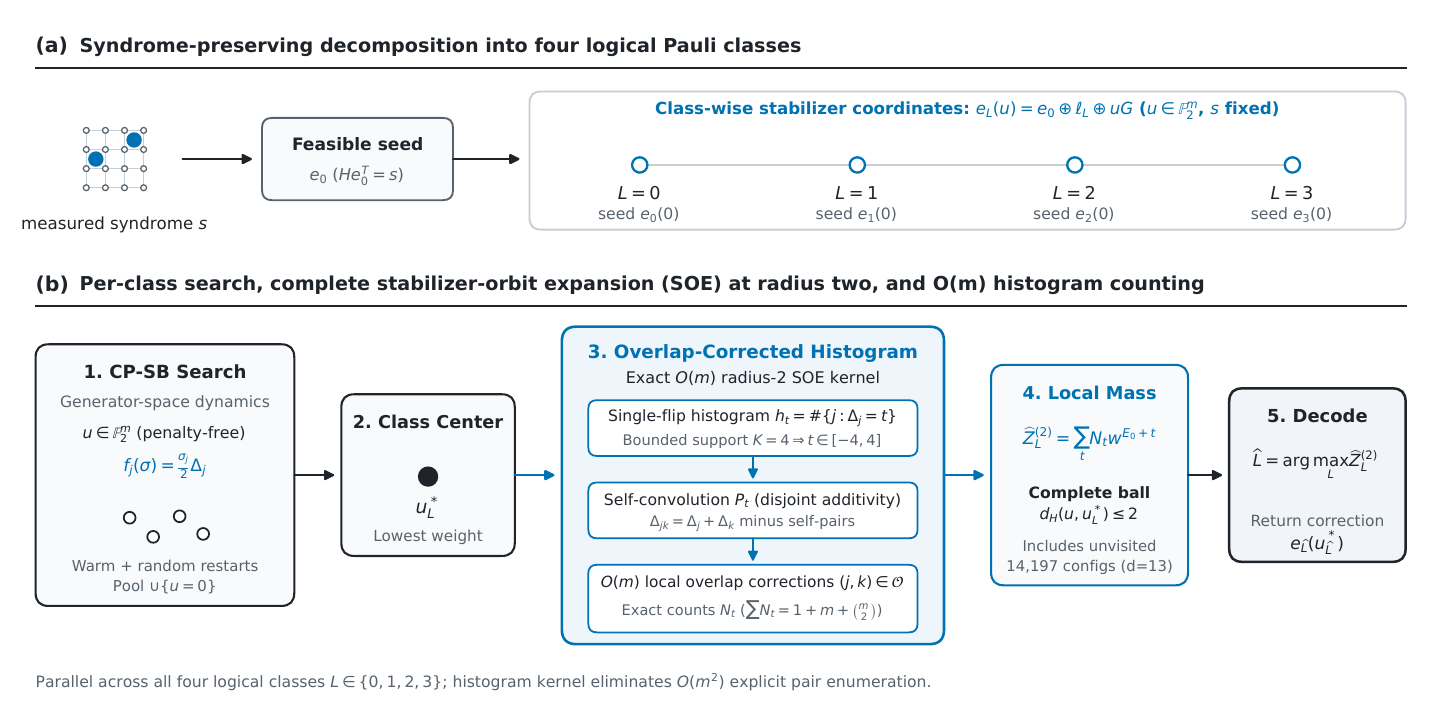}
\caption{Decoding pipeline combining constraint-preserving generator-space search (CP-SB), complete stabilizer-orbit expansion (SOE), and overlap-corrected histogram counting. (a) From a measured syndrome \(s\) and feasible seed \(e_0\), four syndrome-compatible logical-class seeds \(e_L(0)\) (\(L=0,1,2,3\)) are formed; stabilizer-generator flips \(uG\) preserve both syndrome and logical class. (b) Within each class, CP-SB populates a candidate pool (retaining \(u=0\)) to select the lowest-weight center \(u_L^*\). Overlap-corrected histogram counting constructs the single-flip energy-change histogram \(h_t\), performs a fixed-size self-convolution, and applies \(O(m)\) local overlap corrections to evaluate the exact Boltzmann mass \(\widehat Z_L^{(2)}\) over the complete generator-space ball \(d_H(u,u_L^*)\le 2\) (including unvisited configurations). The decoder selects \(\widehat L = \arg\max_L \widehat Z_L^{(2)}\) and returns its center error.}\label{fig:1}
\end{figure*}

Figure~\ref{fig:1} summarizes the decoding pipeline. Within each syndrome-compatible logical class, constraint-preserving generator-space search (CP-SB) identifies a low-weight center, complete stabilizer-orbit expansion (SOE) sums the exact Boltzmann weights over a complete prescribed Hamming ball around that center via overlap-corrected histogram counting, and the decoder selects the class with the largest local mass.

Sections~\ref{sec:objective}--\ref{sec:cpsb} define the objective, feasible Pauli-weight Hamiltonian, and CP-SB dynamics; Secs.~\ref{sec:soe}--\ref{sec:histogram} formalize complete stabilizer-orbit expansion and exact $O(m)$ radius-two counting; and Sec.~\ref{sec:cpsa} defines the matched simulated-annealing control.

\subsection{Decoding objective and logical classes}\label{sec:objective}

We consider independent depolarizing noise on a rotated planar surface code of distance \(d\), with \(n=d^2\) data qubits and \(m=n-1\) independent stabilizer generators. Each qubit experiences \(X\), \(Y\), or \(Z\) with probability \(p/3\). Representing a Pauli error by a binary symplectic vector \(e=(e^x,e^z)\in\mathbb F_2^{2n}\) (with \(Y\) encoded as \((1,1)\) on one qubit and contributing one unit to the Pauli weight \(|e|\)), its probability is
\[
P(e)=(1-p)^n w^{|e|},\qquad w=\frac{p}{3(1-p)}.
\tag{1}\label{eq:1}
\]

Because the code encodes one logical qubit, there are four logical Pauli classes \(L=0,1,2,3\). Let \(s\) be the measured syndrome, \(e_0\) a syndrome-compatible seed, \(G\in\mathbb F_2^{m\times 2n}\) the full-rank matrix whose rows are the independent stabilizer generators, and \(\ell_L\) zero-syndrome logical representatives. Every error in class \(L\) admits a unique representation over \(\mathbb F_2\):
\[
e_L(u)=e_0\oplus\ell_L\oplus uG,\qquad u\in\mathbb F_2^m.
\tag{2}\label{eq:2}
\]

The unnormalized probability mass (partition function) of logical class \(L\) is
\[
\begin{gathered}
Z_L(s)=\sum_u w^{|e_L(u)|}
=\sum_u e^{-\beta E_L(u)},\\
E_L(u)=|e_L(u)|,\quad \beta=\log\frac{3(1-p)}{p},
\end{gathered}
\tag{3}\label{eq:3}
\]
with conditional class probability \(Z_L/\sum_{L'}Z_{L'}\). Maximum-likelihood decoding chooses the class with the largest \(Z_L\) (equivalently, the smallest effective free energy \(-\beta^{-1}\log Z_L\)), where \(\beta\) is fixed by the noise parameter \(p\). By contrast, candidate maximum-a-posteriori selection (candidate-MAP) compares only the lowest energies found in each class; we instead use those lowest-energy candidates as centers for complete local mass aggregation.

\subsection{Exact constraints and the Pauli-weight energy}\label{sec:hamiltonian}

The initial feasible seed \(e_0\) is obtained by matching the \(X\) and \(Z\) syndrome components separately (a binary linear-system solution also provides a valid seed). By Eq.~\eqref{eq:2}, every binary vector \(u\in\mathbb F_2^m\) strictly preserves both the measured syndrome and the logical class without penalty weights or auxiliary variables.

Introducing generator Ising spins \(\sigma_j=(-1)^{u_j}\), define on each qubit \(q\) the transformed \(X\)- and \(Z\)-type parity variables
\[
\begin{gathered}
\tau_q^x=(-1)^{(e_0\oplus\ell_L)_q^x}
\prod_{j:G_{j,q}=1}\sigma_j,
\\
\tau_q^z=(-1)^{(e_0\oplus\ell_L)_q^z}
\prod_{j:G_{j,n+q}=1}\sigma_j.
\end{gathered}
\]
The exact nonidentity indicator at qubit \(q\) is
\[
\mathbf1[e_q\ne I]
=\frac34-\frac14\tau_q^x-\frac14\tau_q^z
-\frac14\tau_q^x\tau_q^z.
\tag{4}\label{eq:4}
\]
Summing Eq.~\eqref{eq:4} over all qubits gives the exact Pauli-weight Hamiltonian \(E_L(\sigma)\), which agrees identically with \(E_L(u)\) at every spin vertex \(\sigma_j=(-1)^{u_j}\). On the rotated surface code, each qubit touches at most two \(X\)-type and two \(Z\)-type generators, so \(E_L(\sigma)\) is a multilinear spin polynomial of interaction order at most four.

\subsection{Constraint-preserving generator-space search (CP-SB)}\label{sec:cpsb}

\emph{Constraint-preserving generator-space search (CP-SB)} evolves continuous-relaxation bifurcation dynamics directly in stabilizer-generator coordinates, mapping sign projections back to strictly feasible physical errors at every step while evaluating exact multilinear interaction forces from discrete flip energies.

For one replica, let \(x,y\in\mathbb R^m\) denote continuous positions and momenta, with \(\operatorname{sgn}(0)=+1\) and binary generator recovery \(u_j=(1-\operatorname{sgn}x_j)/2\). For each logical class and restart mode, CP-SB evolves \(R\) replicas over \(S\) symplectic steps (\(k=0,\ldots,S-1\)):
\[
\begin{gathered}
y\leftarrow y+\Delta t\bigl[-(1-a_k)x+c\,f(\operatorname{sgn}x)\bigr],
\\ x\leftarrow x+\Delta t\,y,
\\ a_k=(k+1)/S.
\end{gathered}
\tag{5}\label{eq:5}
\]
Initial momenta vanish, and after each step any coordinate leaving \([-1,1]\) is clamped to its boundary sign with its momentum reset to zero. Because \(E_L(\sigma)\) is multilinear, the exact negative partial derivative evaluated at any sign vertex \(\sigma=\operatorname{sgn}(x)\) satisfies the discrete flip-energy identity (Appendix~\ref{app:force}):
\[
f_j(\sigma)=\frac{\sigma_j}{2}
\left[E_L(\sigma^{(j)})-E_L(\sigma)\right],
\tag{6}\label{eq:6}
\]
where \(\sigma^{(j)}\) flips spin \(j\). Equation~\eqref{eq:6} allows CP-SB to compute exact higher-order forces directly from local generator flips without introducing quadratic surrogates or penalty terms. The coupling scale is \(c=\kappa/\max(1,\max_j B_j)\), where \(B_j\) is the sum of absolute coefficients of combined energy monomials containing spin \(j\).

Each logical class runs two restart modes of \(R\) replicas each: a warm restart initialized at \(0.08+\mathcal N(0,0.01^2)\) and a random restart initialized uniformly in \((-0.1,0.1)\). Terminal sign configurations together with the seed \(u=0\) form the class candidate pool (intermediate states are not stored). After deduplication, candidates are sorted by Pauli weight with lexicographic bitstring tie-breaking, and the lowest-energy candidate defines the aggregation center \(u_L^*\). Budget notation \(R\times S\) therefore spans \(8R\) trajectories across four classes and two restart modes. The fixed baseline search parameters are \(R=8\), \(S=100\), \(\Delta t=0.45\), and \(\kappa=0.70\).

\subsection{Complete stabilizer-orbit expansion (SOE)}\label{sec:soe}

\emph{Complete stabilizer-orbit expansion (SOE)} replaces single-state candidate-MAP scoring by summing exact Boltzmann weights over a complete prescribed generator-space Hamming ball \(\mathcal B_r(u_L^*)=\{u\in\mathbb F_2^m : d_H(u,u_L^*)\le r\}\) around each class center \(u_L^*\), deterministically incorporating stabilizer-equivalent errors never visited by the search trajectory.

Given the selected centers \(\{u_L^*\}_{L=0}^3\) and generator-flip radius \(r\), the local class mass and decoding rule are
\[
\begin{gathered}
\widehat Z_L^{(r)}=
\sum_{d_H(u,u_L^*)\le r} w^{E_L(u)},
\\ \widehat L=\arg\max_L\widehat Z_L^{(r)}.
\end{gathered}
\tag{7}\label{eq:7}
\]
The decoder outputs the correction \(e_0\oplus\ell_{\widehat L}\oplus u_{\widehat L}^*G\) (breaking ties within relative tolerance \(10^{-15}\) by lowest class index). Because the rows of \(G\) are linearly independent over \(\mathbb F_2\), every vector \(u\in\mathcal B_r(u_L^*)\) maps injectively to a distinct physical Pauli error up to overall phase (Appendix~\ref{app:constraints}). Consequently, \(\widehat Z_L^{(r)}\) is an exact subset sum over \(\mathcal B_r(u_L^*)\) satisfying \(0 < \widehat Z_L^{(r)} \le Z_L\). The radius-one and radius-two balls contain \(1+m\) and \(1+m+\binom{m}{2}\) distinct errors per class; at \(d=13\) (\(m=168\)), these counts reach 169 and 14,197 configurations per class.

\subsection{Overlap-corrected histogram counting for radius two}\label{sec:histogram}

\emph{Overlap-corrected histogram counting} evaluates the complete radius-two stabilizer-orbit mass \(\widehat Z_L^{(2)}\) in linear local work \(O(m)\) under bounded generator support and overlap degree, avoiding the \(O(m^2)\) cost of explicit pair enumeration.

Let \(\Delta_j=E_L(u_L^*\oplus\epsilon_j)-E_L(u_L^*)\) be the integer energy change induced by flipping generator \(j\). Because the Pauli-weight objective is a sum of single-qubit indicators, any pair of generators \((j,k)\) with disjoint physical-qubit supports obeys exact energy additivity:
\[
\Delta_{jk}=\Delta_j+\Delta_k.
\tag{8}\label{eq:8}
\]
We form the integer single-flip histogram \(h_t=\#\{j:\Delta_j=t\}\), compute its self-convolution \((h*h)_t\) to count all ordered generator pairs under the additive law, subtract self-pairs \(2\Delta_j\), and divide by two to obtain unordered pair counts \(P_t\). Finally, for each overlapping generator pair \((j,k)\in\mathcal O\) whose physical supports intersect, we replace its additive bin \(\Delta_j+\Delta_k\) with its true pair energy change \(\Delta_{jk}\). Including the center (\(t=0\)) and single flips yields the exact radius-two integer histogram \(N_t\) (derived in Appendix~\ref{app:histogram}) and the exact local mass
\[
\widehat Z_L^{(2)}=\sum_t N_t\, w^{E_L(u_L^*)+t}.
\]
In implementation, integer counts are verified for nonnegativity and total count \(1+m+\binom{m}{2}\), and probabilities are summed in ascending Pauli-weight order. When every generator acts on at most \(K\) qubits (\(K=4\) on the rotated surface code) and the number of overlapping pairs scales as \(|\mathcal O|=O(m)\), single-flip energy changes lie in \([-K,K]\), the self-convolution has fixed \(O(K^2)\) width, and the entire radius-two counting stage takes \(O(m)\) operations once the physical center and support incidence structure are available.

\subsection{Matched simulated-annealing control (CP-SA)}\label{sec:cpsa}

To isolate the role of search dynamics from representation and inference, our matched simulated-annealing control (CP-SA) retains the exact feasible seeds, class Hamiltonians, candidate-pool construction, and SOE aggregation rule while replacing SB with single-generator Metropolis updates.

With \(C\) chains in each restart mode (warm chains starting at \(u=0\); random chains from uniform binary states), CP-SA executes \(W\) sweeps (budget notation \(C\times W\)) along a geometric temperature schedule from \(T=2.0\) to \(0.05\) (distinct from the channel parameter \(\beta\) in Eq.~\eqref{eq:3}; for \(W=1\), the initial temperature is used). Each sweep proposes flips along a fresh random permutation of all \(m\) generators per chain, accepting non-increasing moves deterministically and energy increases \(\Delta E>0\) with probability \(e^{-\Delta E/T}\). For strict parity with CP-SB, the benchmark prediction pool uses only terminal chain states and the seed \(u=0\), with identical deduplication and tie-breaking.

\section{Evaluation protocol and resource metrics}\label{sec:eval}

We separate independent, pre-specified radius selection, held-out testing, exploratory search-budget analysis, and computational cost measurements so that each claim rests on a clearly defined dataset.

\subsection{Evaluation stages and data separation}\label{sec:stages}

Table~\ref{tab:stages} summarizes the four evaluation stages. Each shot corresponds to one independent physical Pauli error; for paired statistical comparisons, the decoders are evaluated on identical error samples within each cell.

\begin{table*}[t]
\caption{Evaluation stages and dataset roles across code distances \(d\) and physical depolarizing rates \(p\).}\label{tab:stages}
\centering\small
\begin{tabular}{@{}
  >{\raggedright\arraybackslash}p{0.19\linewidth}
  >{\raggedright\arraybackslash}p{0.44\linewidth}
  >{\raggedright\arraybackslash}p{0.29\linewidth}@{}}
\toprule
Stage & Conditions and samples & Role \\
\midrule
Selection & \(d=5\), 7, 9; \(p=0.10\), 0.12; 3,000, 2,000, and 1,000 shots per cell (12,000 total) & Independent selection of SOE radius with fixed CP-SB parameters \\
Main evaluation grid & \(d=3\), 5, 7, 9, 11, 13; \(p=0.04\), 0.05, 0.06, 0.08, 0.10, 0.12, 0.14, 0.16, 0.18 (54 cells; 7.12 million shots) & Held-out benchmark of fixed CP-SB \(8\times 100\) + SOE radius two \\
Budget scan & First 10,000 shots per cell at \(d=9\), 11, 13 and \(p=0.08\)--\(0.18\) (5 configs at \(p=0.18\)) & Exploratory study of replica/chain and step/sweep allocation \\
Extended-budget evaluation & CP-SB \(8\times 400\) at \(d=11\), 13; full cells for \(p\ge 0.08\), first 100,000 shots for \(p\le 0.06\) & Post-scan evaluation of enlarged search steps at larger distances \\
\bottomrule
\end{tabular}
\end{table*}

Prior to generating the held-out grid, radius two was required to reduce pooled failures on the disjoint 12,000-shot selection set and pass a two-sided exact paired test at \(\alpha=0.05\). It corrected 70 errors missed by radius one while missing 40 corrected by radius one (\(P_{\rm test}=0.0054\)), locking in CP-SB \(8\times 100\) with SOE radius two as the fixed-configuration main decoder. Held-out grid cell sizes range from 10,000 to one million shots.

The exploratory budget scan evaluates SB budgets \(8\times 100\), \(16\times 100\), \(32\times 100\), \(64\times 100\), \(8\times 200\), \(8\times 400\), and \(32\times 400\), alongside SA budgets \(8\times 25\), \(8\times 50\), \(8\times 100\), \(8\times 200\), \(16\times 100\), and \(32\times 200\), under candidate-MAP and SOE radii one and two where available.

\subsection{Baselines and reference validation}\label{sec:baselines}

We benchmark against MWPM and correlated BP+OSD as practical accuracy baselines, CP-SA as a matched search-dynamics control, and REF as a near-ML logical-class reference.

\emph{MWPM.} Separate \(X/Z\) matching via PyMatching \cite{ref6}; unit-weight and probability-weighted variants produce identical predictions across the entire grid.

\emph{Correlated BP+OSD.} Combination-sweep BP+OSD-CS \cite{ref7} with order 7, min-sum updates, and \(3n\) iterations on the correlated binary check matrix
\[
\begin{pmatrix}H_Z&0&H_Z\\0&H_X&H_X\end{pmatrix},
\tag{9}\label{eq:9}
\]
with \((X,Z,Y)\) component priors \(p/3\) and physical mapping \(e^x=x\oplus y\), \(e^z=z\oplus y\) (where \(H_X, H_Z\) are the binary \(X\)- and \(Z\)-stabilizer matrices). This correlated baseline strictly outperforms separate-component BP+OSD in every grid cell.

\emph{Reference (REF).} Exact logical-class enumeration at \(d=3\); MPS contraction \cite{ref8} with bond dimension \(\chi=32\) at \(d=5, 7, 9\); and \(\chi=16\) MPS at \(d=11, 13\) augmented by \(\chi=32\) replacements on up to 3,000 difficult shots per cell (identified where a tested decoder failed or disagreed with \(\chi=16\), sampled without replacement with a fixed seed when exceeding 3,000). Across all checked difficult subsets at \(d\ge 11\), \(\chi=16\) vs \(\chi=32\) exhibits at most two disagreements per cell, and an 18-cell \(\chi=32\) vs \(\chi=64\) validation (401--3,000 shots per cell) exhibits at most one disagreement per cell, confirming numerical stability of REF across the tested regimes.

\subsection{Statistical comparisons}\label{sec:stats}

Individual logical error rates (LERs) carry Wilson 95\% confidence intervals. Paired differences on shared shots are tested via exact two-sided McNemar tests with Holm--Bonferroni correction within each comparison family: 54 cells per fixed decoder pair on the main grid, 18 cells per pair in the extended-budget evaluation, and 15, 18, and 18 cells for the three radius-two budget pairs in Supplementary Fig.~\ref{fig:S2}. Difference error bars in Supplementary Fig.~\ref{fig:S2} are conservative per-cell 95\% intervals obtained by differencing Bonferroni-allocated Clopper--Pearson intervals for the two discordant probabilities (each with two-sided failure probability \(0.025\), i.e., \(0.0125\) per tail); pooled discordant counts across cells are reported descriptively.

\subsection{Computational resources and timing}\label{sec:resources}

We separate hardware-agnostic algorithmic resource counts from implementation-specific CPU runtimes. Total single-generator flip-energy evaluations (\(N_{\Delta E}\)) and parallel update rounds (\(D\)) are defined as
\[
\begin{gathered}
N_{\Delta E}^{\rm SB}=8RSm,\qquad
N_{\Delta E}^{\rm SA}=8CWm;\\
D_{\rm SB}=S,\qquad D_{\rm SA}=Wm.
\end{gathered}
\tag{10}\label{eq:10}
\]
Here \(D\) counts sequential update rounds when logical classes, restarts, and replicas/chains run in parallel, while single-chain Metropolis updates in sequential SA remain ordered.

CPU timings are medians over 100 unique nontrivial syndromes at \(p=0.10\) on an AMD EPYC 9754 node using single-process Python 3.11 / NumPy 2.4. CP-SB uses batched vectorized NumPy updates, CP-SA executes Python-level proposals, and PyMatching/BP+OSD invoke compiled backends. Figure~\ref{fig:5} pairs optimized sparse-search/histogram-SOE end-to-end timings and archived baseline timings (with fixed \(\chi=16\) MPS accuracy taken from its own grid record) against existing accuracy records at \(p=0.10\); Table~\ref{tab:timings} additionally reports the remeasured historical explicit-SOE stage from the same optimized campaign (excluding once-per-code support preparation).

\subsection{Scope and protocol boundaries}\label{sec:scope}

To keep the results unambiguous, we state all modeling, statistical, and benchmarking boundaries upfront:
\begin{itemize}
\item \emph{Noise model and metric.} All evaluations use code-capacity independent depolarizing noise; LER denotes logical failure probability per single-shot error rather than per noisy syndrome-extraction round.
\item \emph{Held-out versus exploratory evidence.} Only the 54-cell main grid for fixed CP-SB \(8\times 100\) + SOE radius two constitutes an independent held-out test after radius selection. The budget scan and the resulting \(8\times 400\) extended-budget rule are exploratory analyses (Holm corrections apply per family and do not adjust over exploratory model-selection choices).
\item \emph{Baselines and reference.} Comparisons against BP+OSD apply to the specific correlated OSD-CS check-matrix construction in Eq.~\eqref{eq:9} (which omits explicit per-qubit exclusivity constraints) rather than all BP variants. Targeted \(\chi=32/64\) checks validate numerical stability of REF on difficult subsets rather than certifying exact ML on every large-\(d\) shot; finite-sample LER/REF ratios below unity at low noise reflect rare-event sampling fluctuations.
\item \emph{Statistical interpretation.} Absence of Holm-adjusted significance indicates no detected paired difference at the tested sample size rather than formal equivalence; per-cell Clopper--Pearson difference intervals in Supplementary Fig.~\ref{fig:S2} are distinct from simultaneous Holm tests.
\item \emph{Resource and timing scope.} Equation~\eqref{eq:10} counts search-stage evaluations and sequential-SA rounds only, excluding seeding, aggregation, communication, and parallel colored-SA schedules (analyzed in Sec.~\ref{sec:hardware}). The \(O(m)\) bound in Sec.~\ref{sec:histogram} applies to the local radius-two counting kernel given the center and incidence structure, whereas the archived reference code performs dense candidate reconstruction and cache lookup outside the kernel. Historical CPU timing logs do not record runtime thread environment variables, so strict single-thread execution cannot be independently audited; timing differences between radius one and radius two in Fig.~\ref{fig:5}(b) represent differences of end-to-end medians without per-syndrome confidence intervals.
\end{itemize}

\section{Results}\label{sec:results}

We evaluate the decoder in four stages: held-out accuracy across the full distance--noise grid (Sec.~\ref{sec:res_fixed}), finite-size scaling under enlarged search budgets (Sec.~\ref{sec:res_budget}), the isolated accuracy gain of complete stabilizer-orbit expansion at fixed candidate pools (Sec.~\ref{sec:res_agg}), and the computational cost, 4,300\(\times\) histogram acceleration, and work--depth tradeoffs (Sec.~\ref{sec:res_cost}). Extended resource curves and paired effect-size panels appear in the Supplementary Information (Figs.~\ref{fig:S1}--\ref{fig:p0.18}).

\subsection{Held-out accuracy of the fixed-configuration decoder}\label{sec:res_fixed}

Across all 54 held-out cells (\(d=3\)--\(13\), \(p=0.04\)--\(0.18\)), the fixed-configuration decoder (CP-SB \(8\times 100\) with SOE radius two) outperforms both MWPM and correlated BP+OSD with Holm-adjusted statistical significance in every cell (maximum adjusted \(p\)-values: \(8.7\times 10^{-12}\) versus MWPM and \(0.0077\) versus correlated BP+OSD). Pooled discordant win/loss counts reach 55,081/17,007 against MWPM and 41,739/21,099 against correlated BP+OSD.

\begin{figure*}[t]
\centering\includegraphics[width=\textwidth,height=0.48\textheight,keepaspectratio]{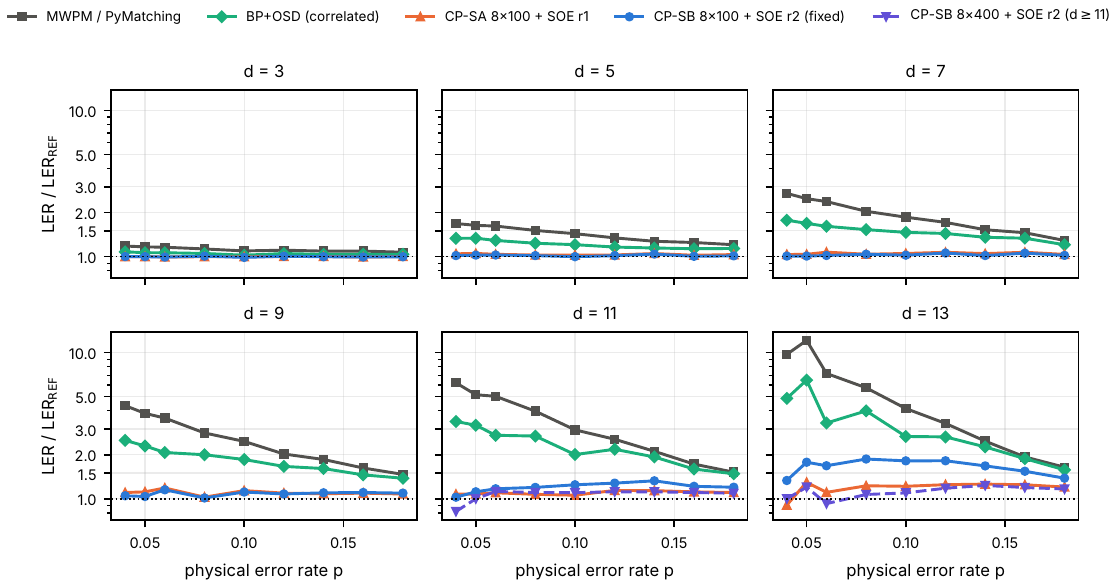}
\caption{Held-out accuracy relative to REF across code distances \(d=3\)--\(13\) and physical depolarizing probabilities \(p=0.04\)--\(0.18\). Solid blue circles denote the fixed-configuration main decoder (CP-SB \(8\times 100\) + SOE radius two); purple downward triangles show the extended-budget CP-SB \(8\times 400\) + SOE radius-two rule at \(d=11, 13\). Baselines include MWPM (PyMatching), correlated BP+OSD, and CP-SA \(8\times 100\) + SOE radius one. The horizontal dotted line marks \(\mathrm{LER}/\mathrm{LER}_{\rm REF}=1\).}\label{fig:2}
\end{figure*}

Figure~\ref{fig:2} plots the accuracy ratio \(\mathrm{LER}/\mathrm{LER}_{\rm REF}\) across all six distances. For \(d\le 9\), fixed CP-SB + SOE stays within \(1.1513\times\) REF across every tested noise rate, with 27 of those 36 cells showing no statistically detected paired difference from REF under Holm correction. At \(d=11\) and \(d=13\), keeping the search budget fixed at \(8\times 100\) opens a larger-code accuracy gap, with peak ratios rising to approximately 1.33 and 1.87, respectively.

\subsection{Finite-size scaling and search-budget allocation}\label{sec:res_budget}

Increasing the CP-SB search length from \(S=100\) to \(S=400\) (CP-SB \(8\times 400\) + SOE radius two) substantially narrows the larger-code gap, reducing point-estimated LER in all 18 extended-budget cells at \(d=11, 13\) (12 significant after Holm correction). For \(p\ge 0.08\), REF ratios tighten from 1.20--1.33 down to 1.09--1.12 at \(d=11\), and from 1.38--1.87 down to 1.07--1.23 at \(d=13\) (Fig.~\ref{fig:2}, purple triangles).

Comparing equal flip-energy evaluation budgets---CP-SB \(8\times 400\) versus \(32\times 100\) (\(4{,}300{,}800\) evaluations at \(d=13\))---highlights the importance of run length alongside replica count. At \(d=13, p=0.12\) (10,000-shot budget scan), \(8\times 400\) achieves a radius-two REF ratio of approximately 1.17 compared with 1.28 for \(32\times 100\). Across all 15 matched cells, the longer run records 1,935/1,643 discordant wins/losses, achieving lower point-estimated LER in 9 cells (1 Holm-significant; Supplementary Fig.~\ref{fig:S2}).

\begin{figure*}[t]
\centering\includegraphics[width=\textwidth,height=0.48\textheight,keepaspectratio]{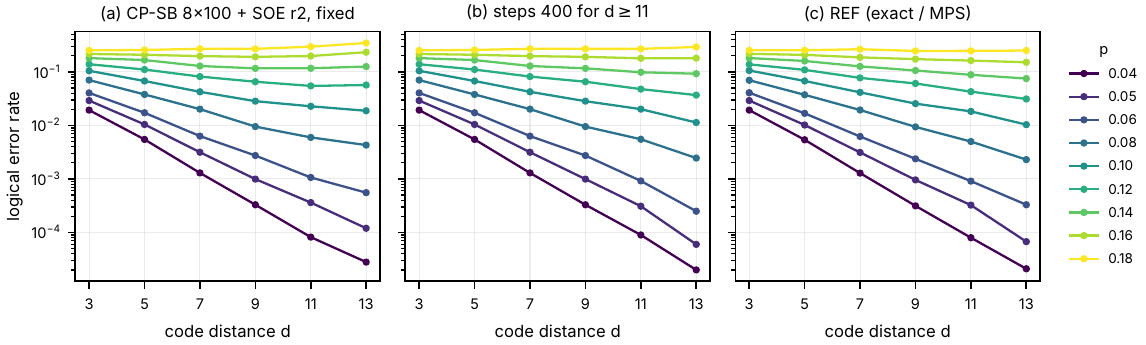}
\caption{Finite-size LER scaling with code distance \(d\) across noise rates \(p=0.04\)--\(0.18\). (a) Fixed-configuration CP-SB \(8\times 100\) + SOE radius two; (b) enlarged search budget (\(S=400\)) applied at \(d=11, 13\); (c) exact/MPS reference (REF). Extending the search budget restores downward scaling across intermediate noise rates and shifts the \(d=11/13\) crossing from \(p\approx 0.1167\) to \(0.1581\) (versus \(0.1765\) for REF).}\label{fig:3}
\end{figure*}

Figure~\ref{fig:3} tracks the resulting finite-size scaling of LER versus code distance \(d\). Under the fixed \(8\times 100\) budget, the finite-size \(d=11/13\) crossing (linearly interpolated in \(\log\mathrm{LER}\) versus \(p\)) occurs near \(p\approx 0.1167\); extending the search to 400 steps at \(d\ge 11\) shifts this finite-size crossing to \(p\approx 0.1581\), moving close to the REF crossing at \(p\approx 0.1765\) and demonstrating strong sensitivity of large-distance performance to search budget.

\subsection{Gains from complete stabilizer-orbit expansion at fixed candidate pools}\label{sec:res_agg}

\begin{figure*}[t]
\centering\includegraphics[width=\textwidth,height=0.48\textheight,keepaspectratio]{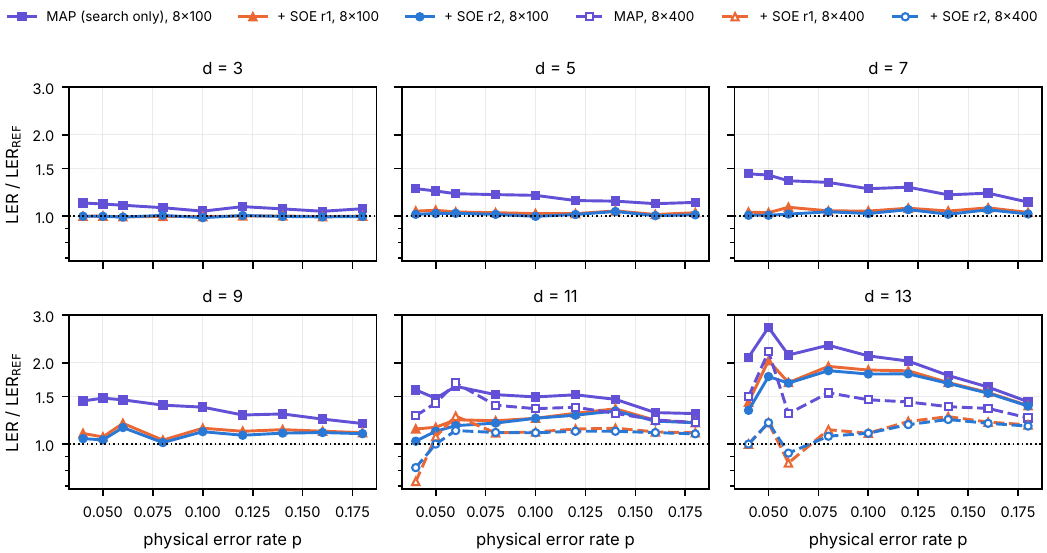}
\caption{Fixed-candidate-pool ablation isolating the gain of complete stabilizer-orbit expansion (SOE) over lowest-energy candidate selection (candidate-MAP). Curves compare candidate-MAP, SOE radius one, and SOE radius two relative to REF under both fixed \(8\times 100\) (solid) and extended \(8\times 400\) (dashed open markers) CP-SB candidate pools.}\label{fig:4}
\end{figure*}

To decouple local degeneracy inference from search quality, we hold the generated candidate pools strictly fixed and compare candidate-MAP, SOE radius one, and SOE radius two. As shown in Fig.~\ref{fig:4}, replacing candidate-MAP with complete stabilizer-orbit expansion yields consistent reductions in logical error rate across the tested code distances, noise rates, and search budgets---even when search is far from global optimality.

On the \(d=13, p=0.12\) 10,000-shot benchmark under the largest scanned budgets, CP-SB \(32\times 400\) reduces \(\mathrm{LER}/\mathrm{LER}_{\rm REF}\) from 1.382 (candidate-MAP) to 1.115 (radius one) and 1.096 (radius two), while matched CP-SA \(32\times 200\) shows an almost identical progression from 1.376 to 1.099 and 1.093. Across the full 54-cell held-out grid for fixed CP-SB \(8\times 100\), extending SOE from radius one to radius two lowers LER in 50 of 54 cells (3 Holm-significant, with pooled discordant wins/losses of 5,222/4,337). At the largest scanned SB and SA budgets for \(d=13\) and \(p\ge 0.10\), both searchers converge toward a comparable residual radius-two REF ratio of 1.075--1.129 (Supplementary Fig.~\ref{fig:S2}, right panel).

\subsection{Computational cost, histogram acceleration, and work--depth tradeoffs}\label{sec:res_cost}

\begin{figure*}[t]
\centering\includegraphics[width=\textwidth,height=0.46\textheight,keepaspectratio]{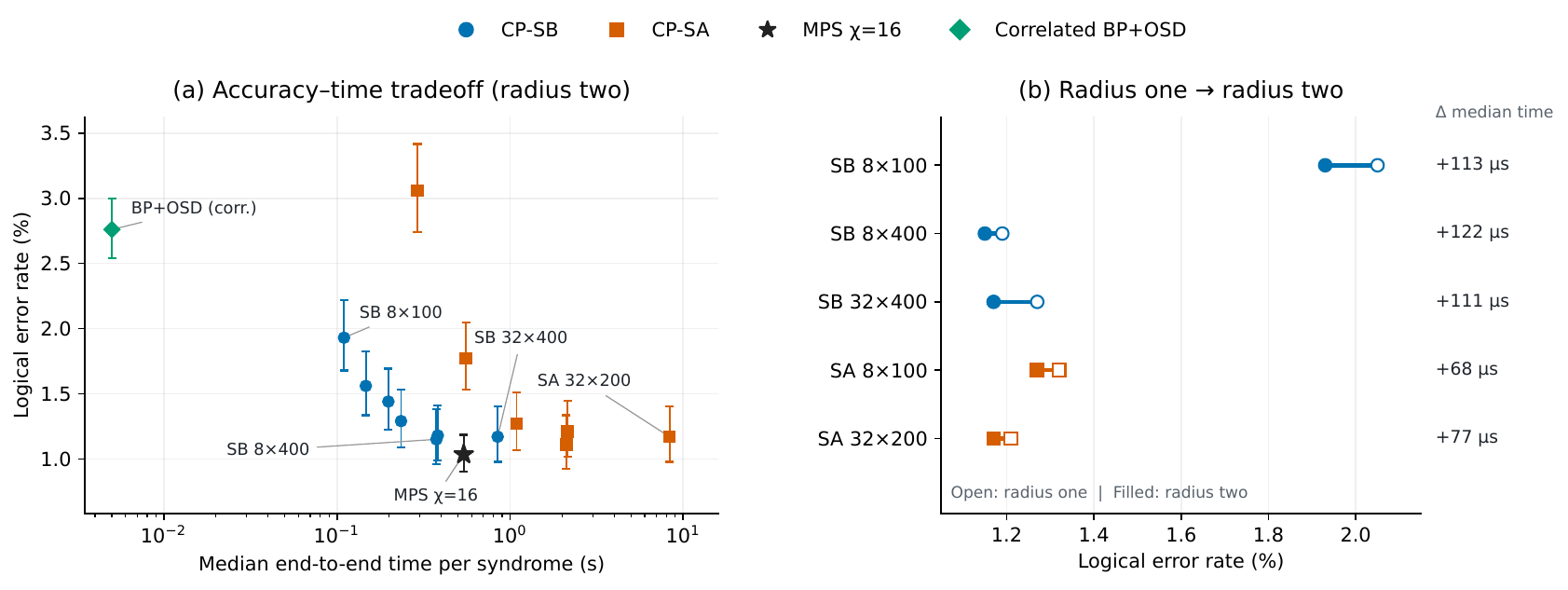}
\caption{Accuracy and end-to-end CPU time at \(d=13, p=0.10\). (a) All archived CP-SB and CP-SA budgets with radius-two SOE compared against fixed-\(\chi=16\) MPS and correlated BP+OSD (vertical bars: Wilson 95\% intervals over 10,000 shots per CP configuration and 20,000 per baseline; horizontal axis: median end-to-end time over 100 nontrivial syndromes, excluding once-per-code preparation). (b) Accuracy gain and incremental median end-to-end time when upgrading from radius-one (open) to radius-two (filled) overlap-corrected histogram aggregation across five representative budgets. Labels denote replicas \(\times\) steps (SB) or chains \(\times\) sweeps (SA).}\label{fig:5}
\end{figure*}

Table~\ref{tab:timings} and Fig.~\ref{fig:5} quantify both the stage-level speedup of overlap-corrected histogram counting and the end-to-end accuracy--time tradeoff at \(d=13, p=0.10\).

\begin{table}[t]
\caption{Median CPU timings per unique nontrivial syndrome at \(d=13, p=0.10\) (100 syndromes, Python 3.11 / NumPy 2.4 on AMD EPYC 9754). Both SOE stage rows correspond to CP-SB \(8\times 100\) pools within the optimized timing campaign.}\label{tab:timings}
\centering\small
\begin{tabular}{@{}lr@{}}
\toprule
Configuration or stage & Median time (s) \\
\midrule
PyMatching decoder & 0.000043 \\
Correlated BP+OSD decoder & 0.0050 \\
MPS, \(\chi=16\) & 0.540 \\
MPS, \(\chi=32\) & 3.269 \\
CP-SB search only, \(8\times 100\) & 0.104 \\
CP-SB search only, \(8\times 400\) & 0.369 \\
CP-SB search only, \(32\times 400\) & 0.841 \\
CP-SA search only, \(8\times 100\) & 1.084 \\
CP-SA search only, \(32\times 200\) & 8.33 \\
Explicit radius-two SOE (historical) & 3.540 \\
\textbf{Histogram radius-two SOE (optimized)} & \textbf{0.000816} \\
End-to-end: CP-SB \(8\times 100\) + SOE radius two & 0.110 \\
End-to-end: CP-SB \(8\times 400\) + SOE radius two & 0.375 \\
\bottomrule
\end{tabular}
\end{table}

\emph{4,300\(\times\) radius-two stage speedup.} For \(d=13\) CP-SB \(8\times 100\) pools (14,197 radius-two configurations per class), overlap-corrected histogram counting reduces the radius-two aggregation stage from \(3.540\text{ s}\) (explicit pair enumeration) to \(0.000816\text{ s}\)---an approximately 4,300-fold stage-specific speedup that turns local aggregation from the dominant bottleneck into less than 1\% of total decode time. Cross-validation across 42,800 decodes (covering CP-SB \(8\times 100\), CP-SB \(8\times 400\) at \(d\ge 11\), and CP-SA \(8\times 100\) for radii one and two) verified identical candidate pools between sparse and full-vector search, zero changes in decoded class or tie outcomes, and a maximum relative class-score difference of \(1.2\times 10^{-15}\). Across all five representative SB and SA configurations in Fig.~\ref{fig:5}(b), upgrading from radius one to radius two lowers point-estimated LER while increasing median end-to-end decode time by only 68--122~\(\mu\)s.

\emph{End-to-end accuracy--time tradeoff.} In Fig.~\ref{fig:5}(a), CP-SB \(8\times 400\) with radius-two SOE completes in \(0.375\text{ s}\) per syndrome---approximately 30.5\% less time than fixed-\(\chi=16\) MPS (\(0.540\text{ s}\))---at 1.15\% LER versus 1.035\% for MPS, while cutting LER by more than half relative to correlated BP+OSD (2.76\% LER at \(0.0050\text{ s}\)).

\emph{Algorithmic work--depth tradeoff against sequential SA.} Under Eq.~\eqref{eq:10} at \(d=13\), selected radius-two pairs with no Holm-significant accuracy difference across their 18-cell comparison families (Supplementary Figs.~\ref{fig:S1}--\ref{fig:S2}) reveal a clear work--depth tradeoff: CP-SB \(8\times 400\) uses \(4\times\) the flip-energy evaluations of CP-SA \(8\times 100\) but 400 versus 16,800 sequential update rounds (\(42\times\) fewer); CP-SB \(32\times 400\) uses \(2\times\) the evaluations of CP-SA \(32\times 200\) but 400 versus 33,600 sequential rounds (\(84\times\) fewer). As analyzed in Sec.~\ref{sec:hardware}, exploiting four-coloring parallelism in SA substantially narrows this round-count gap.

\section{Discussion}\label{sec:discussion}

\subsection{Interplay between search quality and local truncation}\label{sec:disc_trunc}

Complete stabilizer-orbit expansion transforms a single low-energy candidate per logical class into an exact local partition-function estimate \(\widehat Z_L^{(r)}\). Because different logical classes can carry different fractions of probability mass outside \(\mathcal B_r(u_L^*)\), exact local evaluation improves decoding in practice without certifying the global ordering of full class masses \(Z_L\). Both search coverage and local truncation can contribute to the residual 1.075--1.129 REF gap observed at \(d=13\) under the largest tested budgets. Although the equal-work comparison favors longer runs over more replicas on most \(d=13\) slices and both SB and SA plateau near similar residual ratios, separating truncation error from residual search suboptimality remains an important open direction. Multi-center or adaptive-neighborhood extensions offer a natural next step, provided duplicate configurations across overlapping balls are excluded without sacrificing linear counting efficiency.

\subsection{Parallel hardware mapping and four-colored annealing}\label{sec:hardware}

The Python/NumPy CPU runtimes in Table~\ref{tab:timings} (0.11--0.38 s at \(d=13\)) are several orders of magnitude slower than the microsecond-scale syndrome-extraction cycles of superconducting surface-code hardware \cite{ref2}. Nevertheless, the mathematical structure of CP-SB + SOE maps cleanly onto fixed-latency parallel architectures. In stabilizer-generator coordinates, each flip-energy change \(\Delta_j\) depends on at most \(K=4\) qubits, so the interaction force in Eq.~\eqref{eq:6} reduces to bounded-fan-in integer logic and the SB state update in Eq.~\eqref{eq:5} acts elementwise. With sufficient parallel lanes across generators, classes, restarts, and replicas, an \(S\)-step search completes in \(S\) synchronous rounds independent of code distance \(d\). Radius-two overlap-corrected histogram counting likewise reduces to integer histogramming, a fixed-size self-convolution, and \(O(m)\) local overlap updates [Eqs.~\eqref{eq:A1}--\eqref{eq:A2}], yielding a syndrome-independent control flow.

Crucially, the same bounded physical locality also enables parallel simulated annealing. Because rotated surface-code plaquettes can be partitioned into four color classes whose generator supports are mutually disjoint within each color, a four-colored parallel SA sweep requires 4 update rounds rather than \(m\). Table~\ref{tab:workdepth} places sequential SA alongside this four-colored scheduling bound for the matched \(d=13\) budgets: relative to four-colored SA, the round-count ratio drops from \(42\text{--}84\times\) to \(1\text{--}2\times\) (400 vs 400 rounds for \(8\times 400\) / \(8\times 100\); 400 vs 800 rounds for \(32\times 400\) / \(32\times 200\)), although color-ordered updates can alter annealing accuracy and require direct empirical verification. Practical hardware deployment would also require a fast hardware seed (e.g., matching or a fixed \(\mathbb F_2\) linear map) and fixed-point arithmetic verification.

\begin{table}[t]
\caption{Search resource comparison for selected radius-two CP-SB and CP-SA pairs at \(d=13\) (\(m=168\)), contrasting measured sequential SA rounds against the four-colored parallel SA schedule bound.}\label{tab:workdepth}
\centering\small
\begin{tabular}{@{}lrrr@{}}
\toprule
Decoder budget & Flip-energy evals \(N_{\Delta E}\) & Sequential rounds \(D\) & 4-color parallel rounds \\
\midrule
CP-SB \(8\times 400\) & \(4{,}300{,}800\) & 400 & 400 (synchronous) \\
CP-SA \(8\times 100\) & \(1{,}075{,}200\) & 16,800 & 400 (schedule bound) \\
\midrule
CP-SB \(32\times 400\) & \(17{,}203{,}200\) & 400 & 400 (synchronous) \\
CP-SA \(32\times 200\) & \(8{,}601{,}600\) & 33,600 & 800 (schedule bound) \\
\bottomrule
\end{tabular}
\end{table}

\subsection{Extensions beyond the code-capacity surface code}\label{sec:extensions}

Algebraically, stabilizer-generator coordinates apply to any binary stabilizer code with an independent generator basis and \(4^k\) logical Pauli classes for \(k\) encoded qubits. Small fixed-\(k\) topological families with bounded-weight local bases---such as 2D planar color codes, where stabilizer-coordinate Ising optimization has already been demonstrated \cite{ref16}---are direct candidates for complete stabilizer-orbit expansion. However, extending overlap-corrected histogram counting requires bounded generator support \(K\) and linear overlap count \(|\mathcal O|=O(m)\), and linear independence of the chosen basis is essential to prevent double-counting physical errors. For high-rate quantum low-density parity-check (qLDPC) codes, enumerating \(4^k\) logical classes becomes intractable without class-factorization or targeted observable decoding.

Under circuit-level noise, decoding operates on spacetime fault mechanisms rather than data-qubit Pauli errors. While kernel coordinates of stacked detector and logical-observable check matrices preserve both syndrome and logical class in principle, extending overlap-corrected histogram counting to circuit-level graphs requires handling nonuniform fault log-likelihood weights (breaking integer-bin convolution), potential higher-weight kernel basis vectors, and dense spacetime overlap degrees.

\subsection{Limitations}\label{sec:limitations}

We summarize the principal limitations of the present study:
\begin{enumerate}
\item \emph{Local truncation.} Radius-two SOE provides an exact lower bound on each unnormalized class mass \(Z_L\), not an exact class probability or global ordering certificate; omitted mass fractions may differ across classes.
\item \emph{Large-distance budget scaling.} Fixed \(8\times 100\) search exhibits an accuracy gap at \(d=11, 13\); narrowing this gap with \(S=400\) relies on an exploratory rule selected after inspecting the budget scan rather than an independent held-out test.
\item \emph{Hardware latency unmeasured.} CPU runtimes reflect implementation differences between Python/NumPy and compiled backends and do not capture memory traffic, synchronization, occupancy, or fixed-point quantization effects on dedicated parallel hardware. Fewer algorithmic update rounds do not by themselves establish hardware speedup.
\item \emph{Parallel SA not empirically benchmarked.} Our CP-SA experiments use sequential single-generator sweeps; empirical accuracy and runtime comparisons against four-colored parallel SA remain for future work.
\item \emph{Code-capacity scope.} All benchmarks treat code-capacity independent depolarizing noise on rotated surface codes; circuit-level noise and high-rate qLDPC codes are not evaluated here.
\end{enumerate}

\section{Conclusion}\label{sec:conclusion}

We have introduced a decoding framework that couples \emph{constraint-preserving generator-space search} (CP-SB) with \emph{complete stabilizer-orbit expansion} (SOE) and \emph{overlap-corrected histogram counting} for logical-class inference on rotated surface codes. Evolving SB dynamics in independent stabilizer-generator coordinates strictly enforces syndrome and logical-class feasibility without penalty terms while computing exact multilinear forces from discrete flip energies. Around each class center, SOE deterministically incorporates unvisited degenerate errors across the complete generator-space ball, and at radius two our overlap-corrected histogram kernel evaluates all \(1+m+\binom{m}{2}\) configurations exactly in \(O(m)\) local work under bounded locality---delivering a roughly 4,300-fold stage speedup at \(d=13\) (down to \(0.816\text{ ms}\), with a 68--122~\(\mu\)s difference in median end-to-end time between radius one and radius two).

On 7.12 million held-out code-capacity depolarizing shots across 54 distance--noise conditions, fixed-budget CP-SB + SOE outperforms MWPM and correlated BP+OSD in every cell and stays within \(1.1513\times\) REF up to \(d=9\). Fixed-candidate-pool ablations confirm that local degeneracy aggregation consistently improves over candidate-MAP regardless of search engine, while matched CP-SA controls clarify the interplay between search work, sequential versus four-colored parallel update depth, and larger-distance accuracy. Together, these results establish complete local degeneracy aggregation as a fast, principled bridge between optimization-based search and near-maximum-likelihood decoding, motivating future work on multi-center estimators, parallel hardware realizations, and fault-mechanism extensions for circuit-level QEC.

\paragraph*{Supplementary information}
The Supplementary Information contains accuracy-versus-resource curves across all scanned noise rates (\(p=0.08\)--\(0.18\)) and paired effect-size comparisons for the search-budget study.

\section*{Declarations}

\paragraph*{Funding}
This study was financed, in part, by the S\~ao Paulo Research Foundation (FAPESP), Brasil, Process Numbers \#2025/25586-5 (postdoctoral fellowship of Y.C.) and \#2021/02120-0.

\paragraph*{Competing interests}
The authors declare no competing financial or non-financial interests.

\paragraph*{Data availability}
The summary result files supporting Figs.~\ref{fig:2}--\ref{fig:5}, Tables~\ref{tab:stages}--\ref{tab:timings}, and the Supplementary Information are openly available on GitHub \cite{code}. The per-shot decoding records for the evaluation samples are openly available on Zenodo \cite{data}.

\paragraph*{Code availability}
The decoder implementation, run instructions, and analysis/plotting scripts are openly available on GitHub \cite{code}.

\paragraph*{Author contributions}
Both authors conceived the study, developed the algorithm and software, analyzed the benchmark data, and wrote and approved the manuscript.

\paragraph*{Use of generative AI}
Generative AI tools (OpenAI ChatGPT and Anthropic Claude) were used to assist with software development and language editing. The authors reviewed and verified all AI-assisted output and take full responsibility for the manuscript and software.

\appendix

\section{Exact identities and locality conditions}\label{app:identities}

This appendix derives the exact identities underlying constraint preservation, discrete flip-energy forces, and overlap-corrected radius-two histogram counting in Sec.~\ref{sec:methods}, together with the bounded-locality conditions for \(O(m)\) evaluation.

\subsection{Constraint preservation and injective counting}\label{app:constraints}

All binary arithmetic is over \(\mathbb F_2\), and Pauli errors are identified up to global phase. Let \(H\) denote the binary syndrome map in the \((X\mid Z)\) symplectic convention so that \(HG^T=0\); when the measured checks match the rows of \(G\) in order, \(H=GJ\) with
\[
J=\begin{pmatrix}0&I_n\\I_n&0\end{pmatrix}.
\]
Because logical representatives satisfy \(H\ell_L^T=0\), Eq.~\eqref{eq:2} yields
\[
He_L(u)^T=He_0^T+H\ell_L^T+HG^Tu^T=s
\]
for every \(u\in\mathbb F_2^m\). Varying \(u\) multiplies the error by a stabilizer and thus preserves its logical class. Since \(\operatorname{rank}_{\mathbb F_2}G=m\), \(uG=vG\) implies \(u=v\); hence any generator-space ball \(\mathcal B_r(u_L^*)\) maps injectively to distinct physical Pauli errors. (Using linearly dependent generators would preserve syndrome feasibility but could duplicate physical errors in the sum.)

For \(0<p<1\), \(w=p/[3(1-p)]\) is strictly positive and finite. For any integer radius \(r\ge 0\), \(\mathcal B_r(u_L^*)\) contains its center \(u_L^*\), yielding the exact subset-sum lower bound
\[
\begin{gathered}
Z_L-\widehat Z_L^{(r)}
=\sum_{u\notin\mathcal B_r(u_L^*)}w^{E_L(u)}\ge 0,
\\ 0<\widehat Z_L^{(r)}\le Z_L.
\end{gathered}
\]

\subsection{Discrete flip energies and multilinear force}\label{app:force}

Any multilinear spin Hamiltonian can be decomposed with respect to spin \(\sigma_j\in\{\pm 1\}\) as \(E(\sigma)=A_j(\sigma_{\ne j})+\sigma_j b_j(\sigma_{\ne j})\), where neither \(A_j\) nor \(b_j\) depends on \(\sigma_j\). Flipping spin \(j\) produces the exact energy change
\[
\Delta_j=E(\sigma^{(j)})-E(\sigma)=-2\sigma_j b_j.
\]
Using \(\sigma_j^2=1\) at any spin vertex gives
\[
\frac{\sigma_j}{2}\Delta_j=-b_j
=-\frac{\partial E}{\partial\sigma_j},
\]
which proves Eq.~\eqref{eq:6}. Here \(b_j\) denotes the local effective field on spin \(j\) (distinct from the coupling normalization bound \(B_j\) in Sec.~\ref{sec:cpsb}). In CP-SB, Eq.~\eqref{eq:6} is evaluated at the projected sign vertex \(\sigma=\operatorname{sgn}(x)\) with \(\operatorname{sgn}(0)=+1\).

\subsection{Overlap-corrected radius-two histogram identity}\label{app:histogram}

Fix a logical class \(L\) and center \(u_L^*\) with baseline energy \(E_0=E_L(u_L^*)\), and let \(\epsilon_j\) denote the \(j\)th binary unit vector. Define the single- and pair-flip energy changes
\[
\begin{gathered}
\Delta_j=E_L(u_L^*\oplus\epsilon_j)-E_0,
\\
\Delta_{jk}=E_L(u_L^*\oplus\epsilon_j\oplus\epsilon_k)-E_0
\qquad (j<k).
\end{gathered}
\]
Let \(h_t=\#\{j:\Delta_j=t\}\) be the integer single-flip histogram, and define its discrete self-convolution \((h*h)_t=\sum_{a\in\mathbb Z}h_a h_{t-a}\). Because \((h*h)_t\) counts all ordered pairs including self-pairs \((j,j)\) with sum \(2\Delta_j\), removing self-pairs and dividing by two gives the exact additive histogram over all unordered distinct pairs:
\[
P_t=\frac{1}{2}\left[(h*h)_t-\sum_j\mathbf1[t=2\Delta_j]\right].
\tag{A1}\label{eq:A1}
\]

Because the Pauli-weight objective is a sum of single-qubit indicators, any pair \((j,k)\) with disjoint physical-qubit supports satisfies \(\Delta_{jk}=\Delta_j+\Delta_k\). Let \(\mathcal O\) denote the set of unordered pairs \(j<k\) whose physical-qubit supports intersect (including \(X\)- and \(Z\)-support overlap on the same qubit). Replacing the additive contribution of every overlapping pair by its exact pair change \(\Delta_{jk}\) and adding the center (\(t=0\)) and single flips yields the exact radius-two histogram
\[
\begin{gathered}
N_t=\mathbf1[t=0]+h_t+P_t
\\+\sum_{(j,k)\in\mathcal O}
\bigl(\mathbf1[t=\Delta_{jk}]-\mathbf1[t=\Delta_j+\Delta_k]\bigr).
\end{gathered}
\tag{A2}\label{eq:A2}
\]
Every overlap correction transfers one unit of count between bins, preserving \(N_t\ge 0\) and \(\sum_t N_t=1+m+\binom{m}{2}\). By injectivity of \(u\mapsto e_L(u)\), the exact local mass over \(\mathcal B_2(u_L^*)\) is
\[
\widehat Z_L^{(2)}=\sum_t N_t\, w^{E_0+t}.
\]

\emph{Locality conditions for \(O(m)\) counting.} If each stabilizer generator acts on at most \(K\) physical qubits, then \(\Delta_j\in[-K,K]\) and \(\Delta_{jk}\in[-2K,2K]\), so the histogram support has fixed width \(O(K)\) and the self-convolution takes \(O(K^2)=O(1)\) operations. If in addition the number of overlapping generator pairs obeys \(|\mathcal O|=O(m)\) (guaranteed by bounded overlap degree), then forming \(h_t\), convolving, and applying Eq.~\eqref{eq:A2} require \(O(m)\) integer operations given the physical center and support incidence lists. Generalizing this bound to nonuniform site-dependent fault weights or correlated multi-qubit noise channels requires re-evaluating both bin discretization and disjoint-support additivity.

\pdfbookmark[1]{References}{refs}

\clearpage
\subsection*{Supplementary Information}
\addcontentsline{toc}{section}{Supplementary Information}
\setcounter{figure}{0}
\renewcommand{\thefigure}{S\arabic{figure}}
\renewcommand{\theHfigure}{supp.\arabic{figure}}
This supplementary document accompanies the main text and provides extended search-resource curves and paired effect-size comparisons for the exploratory budget scan described in Sec.~3.1 of the main text. Section, equation, figure, and table numbers without the prefix ``S'' refer to the main text. All plots reuse the shared 10,000-shot budget-scan samples under the statistical and resource definitions in Secs.~3.3--3.5 of the main text. Underlying code and summary data are openly available as detailed in the Data Availability statement of the main text.

\subsection*{S1. Accuracy versus algorithmic search resources}

\begin{figure}[!htb]
\centering\includegraphics[width=\textwidth,height=0.46\textheight,keepaspectratio]{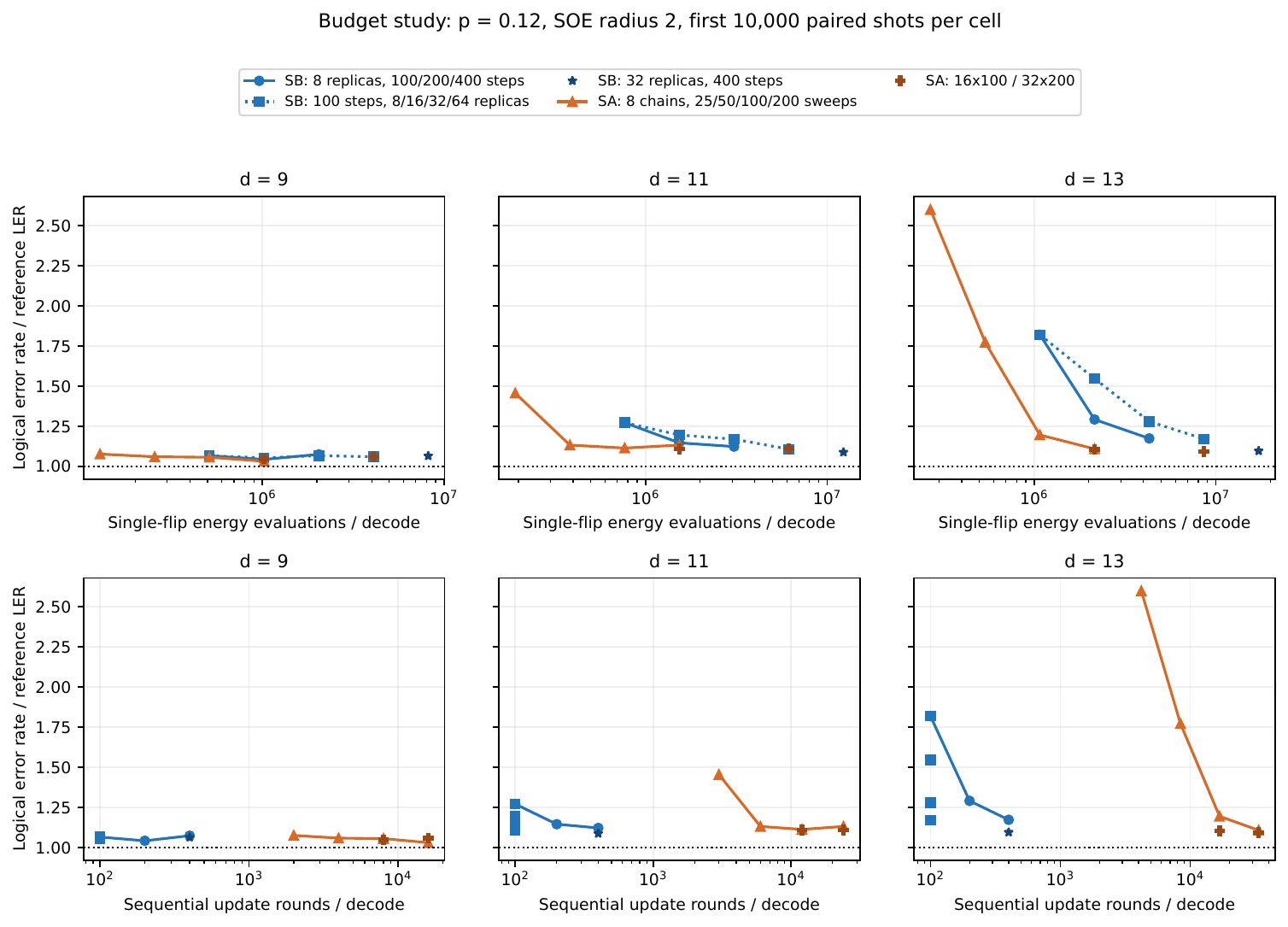}
\caption{Accuracy versus algorithmic search resources at \(p=0.12\) for \(d=9, 11, 13\). All points use complete stabilizer-orbit expansion (SOE) at radius two on the same 10,000 paired shots per cell. Upper row: \(\mathrm{LER}/\mathrm{LER}_{\rm REF}\) versus total flip-energy evaluations \(N_{\Delta E}\). Lower row: \(\mathrm{LER}/\mathrm{LER}_{\rm REF}\) versus sequential update rounds \(D\) under Eq.~\eqref{eq:10} (changing the CP-SB replica count at fixed step count leaves \(D_{\rm SB}\) unchanged). Blue circles vary CP-SB steps at 8 replicas; blue squares vary replicas at 100 steps; the blue star marks \(32\times 400\). Orange triangles vary CP-SA sweeps at 8 chains, with additional SA budgets marked separately. Corresponding slices at \(p=0.08, 0.10, 0.14, 0.16, 0.18\) appear in Figs.~\ref{fig:p0.08}--\ref{fig:p0.18}.}\label{fig:S1}
\end{figure}

Figure~\ref{fig:S1} plots logical error rate relative to REF against both algorithmic search resources defined in Eq.~\eqref{eq:10} of the main text: total single-generator flip-energy evaluations (top row) and sequential update rounds (bottom row). For measured end-to-end CPU times under the optimized sparse-search and overlap-corrected histogram implementation, see Fig.~5 and Table~3 of the main text.

\clearpage\subsection*{S2. Paired effect sizes for matched-budget comparisons}

\begin{figure}[!htb]
\centering\includegraphics[width=\textwidth,height=0.46\textheight,keepaspectratio]{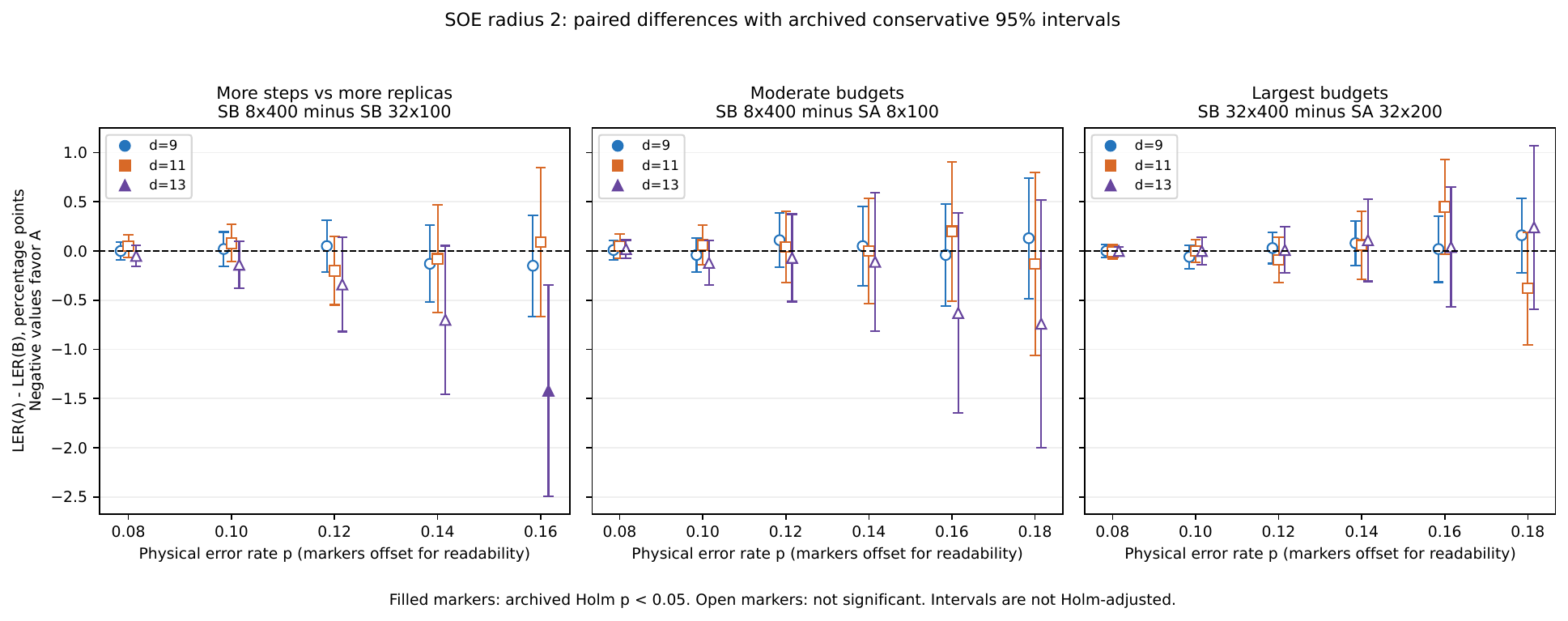}
\caption{Paired effect sizes \(100[\mathrm{LER}(A)-\mathrm{LER}(B)]\) (in percentage points; negative values favor configuration \(A\)) across \(d=9, 11, 13\) with SOE radius two. Left: equal-work allocation comparing CP-SB \(8\times 400\) with CP-SB \(32\times 100\) (15 cells, \(p=0.08\)--\(0.16\); \(32\times 100\) was not evaluated at \(p=0.18\)). Middle and right: selected radius-two pairs comparing CP-SB \(8\times 400\) with CP-SA \(8\times 100\), and CP-SB \(32\times 400\) with CP-SA \(32\times 200\) (18 cells each, \(p=0.08\)--\(0.18\)). Error bars show per-cell conservative 95\% Clopper--Pearson difference intervals (each discordant probability allocated two-sided failure probability 0.025, i.e., 0.0125 per tail); filled markers indicate exact paired McNemar tests passing Holm correction (\(\alpha=0.05\)) within the comparison families defined in Sec.~3.3 of the main text. Horizontal marker offsets are for visual clarity.}\label{fig:S2}
\end{figure}

Figure~\ref{fig:S2} summarizes paired LER differences across the equal-work CP-SB comparison (\(8\times 400\) vs \(32\times 100\)) and the two selected CP-SB versus CP-SA pairs (\(8\times 400\) vs \(8\times 100\), and \(32\times 400\) vs \(32\times 200\)), all evaluated with SOE radius two.

\clearpage\subsection*{S3. Additional noise-rate resource slices}

\begin{figure}[!htbp]
\centering\includegraphics[width=\textwidth,height=0.75\textheight,keepaspectratio]{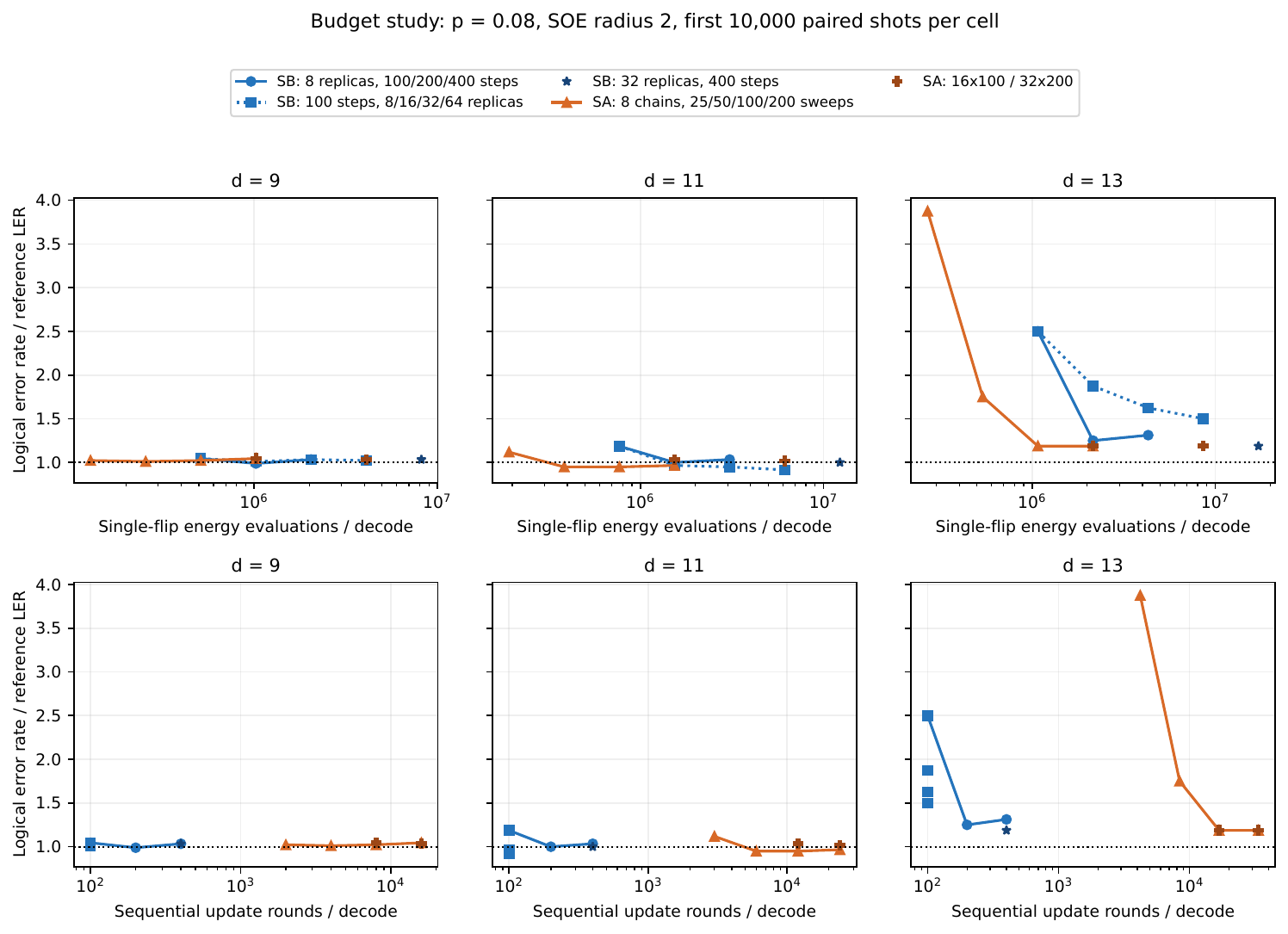}
\caption{As Fig.~\ref{fig:S1}, at \(p=0.08\).}\label{fig:p0.08}
\end{figure}

\begin{figure}[!htbp]
\centering\includegraphics[width=\textwidth,height=0.75\textheight,keepaspectratio]{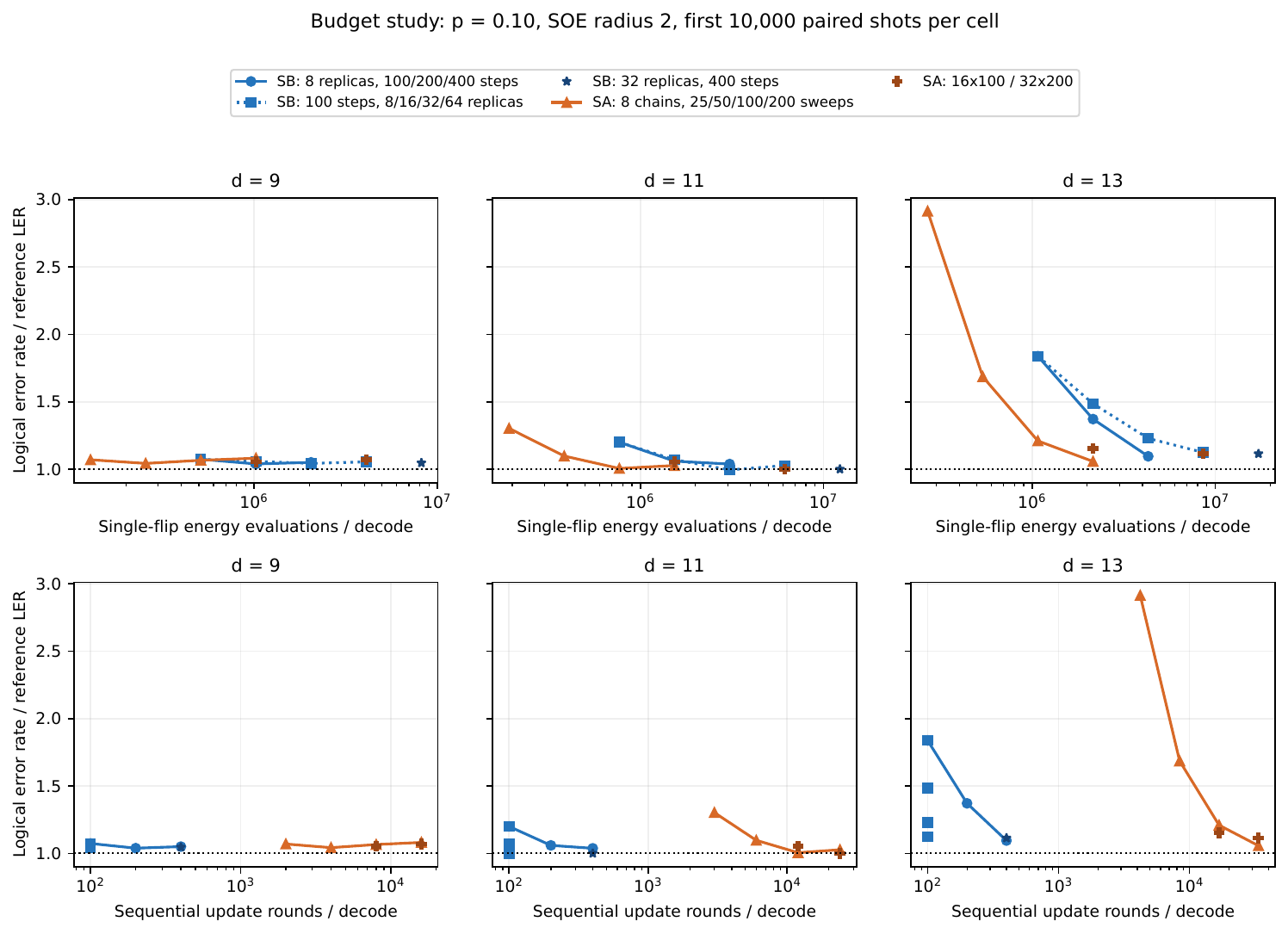}
\caption{As Fig.~\ref{fig:S1}, at \(p=0.10\).}\label{fig:p0.10}
\end{figure}

\begin{figure}[!htbp]
\centering\includegraphics[width=\textwidth,height=0.75\textheight,keepaspectratio]{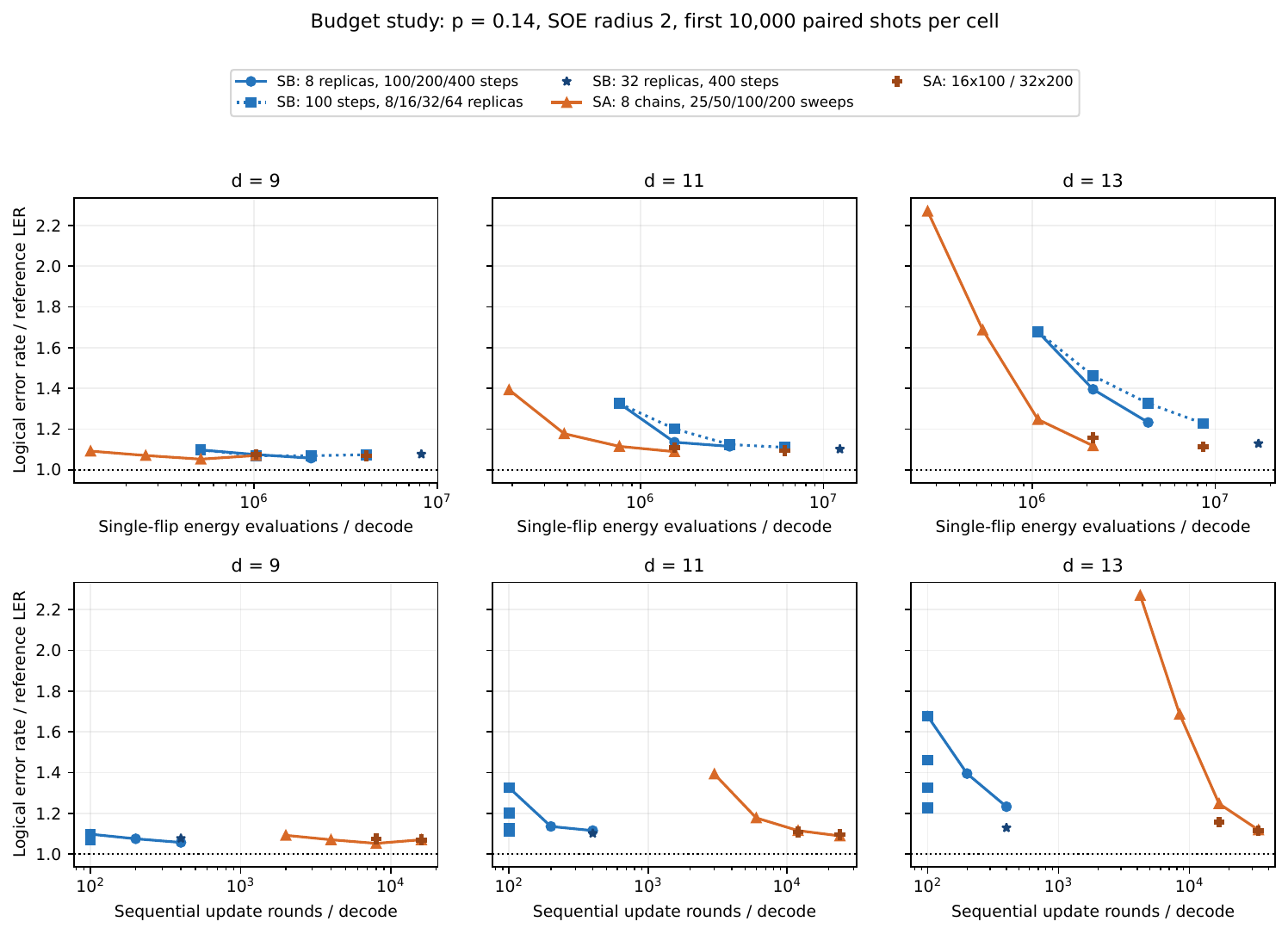}
\caption{As Fig.~\ref{fig:S1}, at \(p=0.14\).}\label{fig:p0.14}
\end{figure}

\begin{figure}[!htbp]
\centering\includegraphics[width=\textwidth,height=0.75\textheight,keepaspectratio]{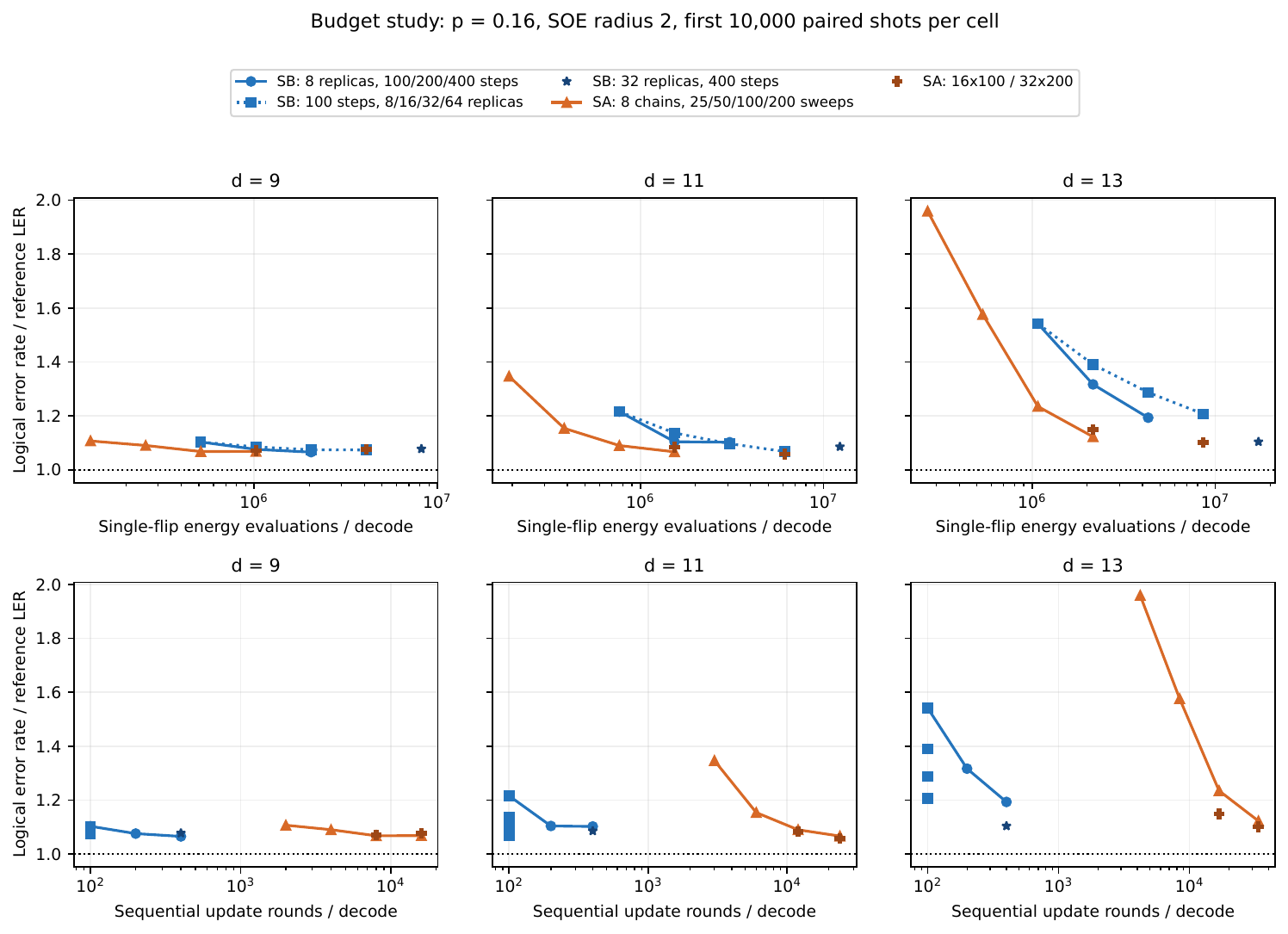}
\caption{As Fig.~\ref{fig:S1}, at \(p=0.16\).}\label{fig:p0.16}
\end{figure}

\begin{figure}[!htbp]
\centering\includegraphics[width=\textwidth,height=0.75\textheight,keepaspectratio]{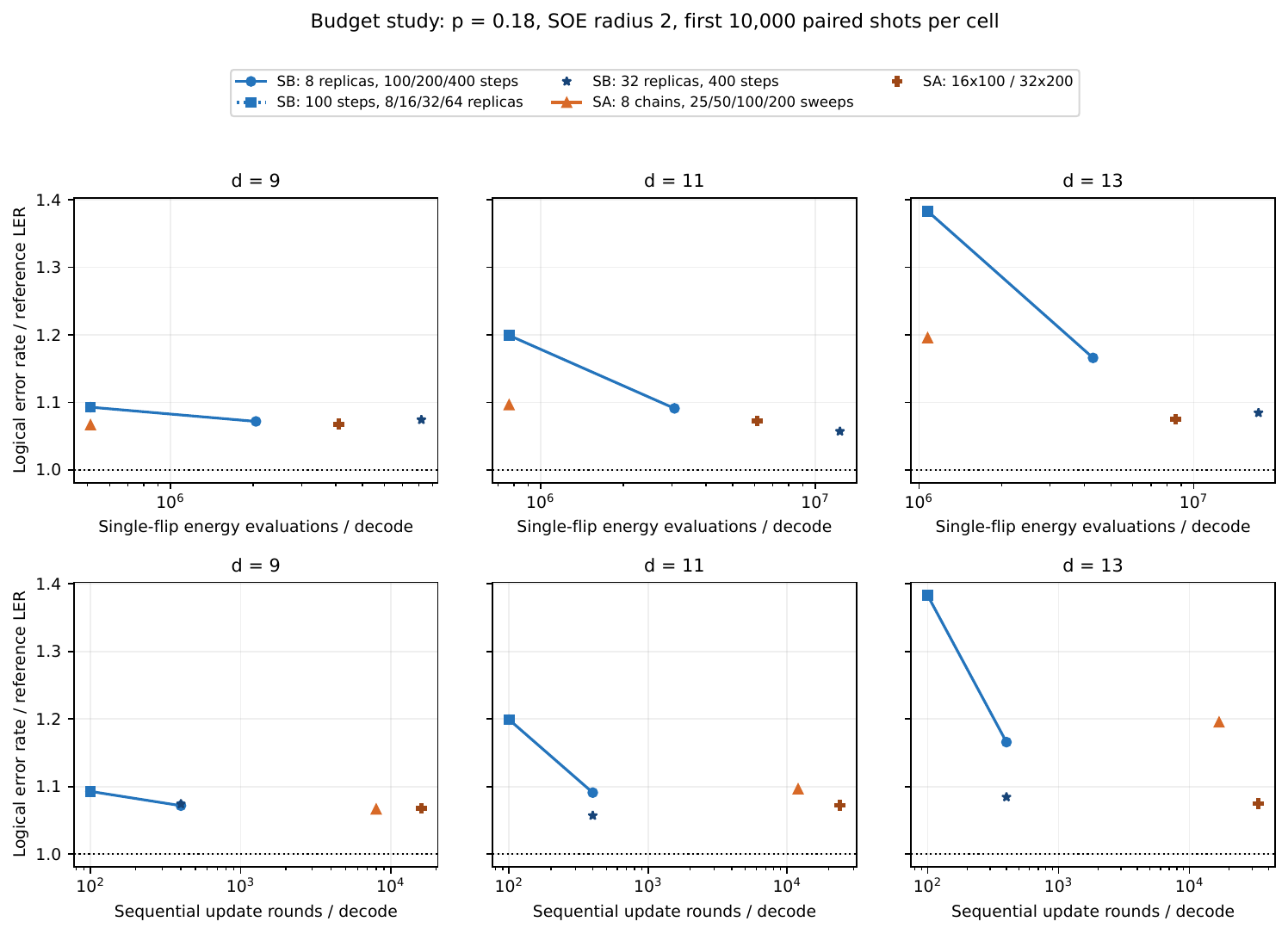}
\caption{As Fig.~\ref{fig:S1}, at \(p=0.18\). Only the configurations evaluated at this noise rate are shown.}\label{fig:p0.18}
\end{figure}

Figures~\ref{fig:p0.08}--\ref{fig:p0.18} provide the remaining scanned noise-rate slices (\(p=0.08, 0.10, 0.14, 0.16, 0.18\)) using the same resource definitions and plotting conventions as Fig.~\ref{fig:S1}.

\end{document}